\documentclass[aps,prstab,twocolumn,superscriptaddress,longbibliography]{revtex4-2}

\usepackage{mathrsfs,amssymb,graphics,subfigure,threeparttable}
\usepackage{graphicx}
\usepackage{amssymb}
\usepackage{enumerate}
\usepackage{amsmath}
\usepackage{fancyhdr}
\usepackage{bm}
\usepackage[squaren]{SIunits}
\usepackage{xcolor}
\usepackage{changes}
\usepackage{soul}
\usepackage{multirow}
\usepackage{hyperref}
\usepackage{lineno}
\hypersetup{
    colorlinks=true,
    linkcolor=blue,
    filecolor=black,      
    citecolor=blue,
    urlcolor=blue,
    }

\begin{document}


\title{Emergence of a tilted beam state from the interplay between ion motion and the hosing instability in plasma-based accelerators}

\author{Yuhui Xia}
\author{Songtang Han}
\author{Xinyang Liu}
\author{Jianghao Hu}
\author{Ziyao Tang}
\author{Zhiyan Yang}
\author{Letian Liu}
\author{Zhuo Pan}
\author{Di Wu}
\affiliation{State Key Laboratory of Nuclear Physics and Technology, and Key Laboratory of HEDP of the Ministry of Education, CAPT, Peking University, Beijing 100871, China}
\author{Xueqing Yan}
\affiliation{State Key Laboratory of Nuclear Physics and Technology, and Key Laboratory of HEDP of the Ministry of Education, CAPT, Peking University, Beijing 100871, China}
\affiliation{Beijing Laser Acceleration Innovation Center, Beijing 100871, China}
\affiliation{Guangdong Institute of Laser Plasma Accelerator Technology, Baiyun, Guangzhou, 510540, China}
\author{Xinlu Xu}
\email{xuxinlu@pku.edu.cn}
\affiliation{State Key Laboratory of Nuclear Physics and Technology, and Key Laboratory of HEDP of the Ministry of Education, CAPT, Peking University, Beijing 100871, China}
\affiliation{Beijing Laser Acceleration Innovation Center, Beijing 100871, China}

\date{\today}

\begin{abstract}
The hosing instability (HI) poses a critical challenge to preserving the beam quality of witness electrons in plasma-based accelerators. While background ion motion can mitigate the HI, its self-consistent coupling to the transverse beam dynamics remains intricate. In this paper, we investigate the coupled evolution of a witness beam subject to both ion motion and the HI using theoretical modeling and three-dimensional particle-in-cell simulations. The nonlinear focusing force induced by ion motion drives intra-slice phase mixing, leading to the realignment of the beam tail toward the head at the expense of transverse emittance growth. More importantly, we demonstrate that the dynamic competition between this ion-motion-induced realignment and HI-driven centroid amplification ultimately drives the beam into a saturated, tilted state. This saturated tilt amplitude is largely decoupled from the initial beam tilt and scales approximately linearly with the initial head-slice offset, and is substantially reduced in the relativistic ion-motion regime due to enhanced nonlinear focusing forces. Finally, we show that this internally generated tilt is significantly amplified during subsequent beam extraction and transport as the betatron function expands, posing a potential challenge for downstream applications in high-energy colliders and light sources.
\end{abstract}


\maketitle


\section{\label{sec:level1}Introduction}
Plasma-based accelerators (PBAs), driven either by ultrashort, high-intensity laser pulses \cite{PhysRevLett.43.267} or by relativistic charged particle beams \cite{chen1985acceleration}, sustain acceleration gradients of tens to hundreds of $\giga\volt\per\meter$ over centimeter- to meter-scale plasmas \cite{faure2004laser, geddes2004high, mangles2004monoenergetic, RevModPhys.81.1229}. Energy gains reaching $\sim10$ GeV have been demonstrated in both laser- and electron-beam-driven PBAs \cite{blumenfeld2007energy, Litos_2016, aniculaesei2024acceleration, picksley2024matched}. Recently, laser-driven PBAs have achieved notable improvements in electron beam quality (emittance and energy spread), progressively approaching the levels required for advanced light sources \cite{wang2016high, ke2021near}, as recently demonstrated by the generation of free-electron lasing at 27~nm \cite{wang2021free}. These milestones underscore the promise of PBAs to substantially miniaturize future accelerator infrastructure.

A major obstacle hindering the realization of high-energy, high-brightness PBAs is the hosing instability (HI). This instability originates from transverse asymmetries in the drive and witness beam distributions or from initial misalignments between them \cite{PhysRevLett.67.991, PhysRevLett.99.255001}. The coupling between the nonlinear plasma wake and the beam exponentially amplifies these seed perturbations, leading to severe beam quality degradation and particle loss. Mitigating the HI relies on disrupting the coherent transverse motion of the electrons by introducing a spread in their betatron oscillation frequencies, analogous to BNS damping \cite{BNS1983}. Such a frequency spread can be induced by imparting a large energy chirp or an uncorrelated energy spread to the beams \cite{PhysRevLett.118.174801, 2018IEEEmitigation}, by applying an axially varying focusing gradient within either a quasilinear \cite{PhysRevLett.119.244801} or an elliptical plasma wake \cite{han2026hightr}, or by employing a wide beam \cite{PhysRevLett.121.064803}. While an energy chirp, energy spread, or large spot size can effectively suppress driver-induced HI, mitigating the witness-beam HI—whether arising from intrinsic imperfections or offset seeds—remains a formidable challenge, as the witness beam quality must be strictly preserved for downstream applications. Furthermore, although an elliptical wake can suppress witness-beam HI, it requires additional shaping of the driver profiles, introducing significant experimental complexity \cite{han2026hightr}.

In regimes where particle beams carry sufficient charge and are tightly focused, the background plasma ions can undergo non-negligible transverse displacement, generating an axially varying, highly nonlinear focusing force experienced by a witness beam \cite{PhysRevLett.95.195002, PhysRevLett.118.244801}. This nonlinear force has been demonstrated to effectively mitigate the HI in both the nonrelativistic and relativistic ion-motion regimes \cite{PhysRevLett.121.264802, 2018IEEEmitigation}. Furthermore, recent studies indicate that an initially misaligned witness beam can be realigned toward the wake axis by a small degree of driver-induced ion motion \cite{Lance2025PRL}. Collectively, these findings suggest that naturally occurring ion motion could provide an inherent and passive mechanism for mitigating the witness-beam HI.

Motivated by these possibilities, we present a systematic theoretical and particle-in-cell (PIC) simulation study on the transverse dynamics of a witness beam governed by the interplay between ion motion and the HI. We show that, in the absence of the HI, the offset-induced slice emittance growth scales quadratically with the initial transverse separation between the beam slice and the ion centroid, and is equally partitioned between the two transverse planes. More importantly, we demonstrate that the dynamic competition between ion-motion-induced realignment and HI-driven amplification drives the witness beam into a state of saturated tilt oscillation. The amplitude of this saturated oscillation is decoupled from the initial beam tilt, scaling approximately linearly with the initial transverse offset of the beam head for given operating parameters. Furthermore, this internally generated tilt is substantially amplified during beam extraction and transport as the betatron function expands, posing a potential challenge for downstream applications.

The remainder of this paper is organized as follows. In Sec.~\ref{sec:level1}, we outline the theoretical framework for the HI coupled with ion motion. In Sec.~\ref{sec:two_slice}, we utilize a simplified two-slice beam model propagating through an ion column to elucidate the transverse oscillation dynamics of both untilted and tilted beams, demonstrating how intra-slice phase mixing realigns the tail with the head at the expense of emittance growth. In Secs.~\ref{sec:nonrela} and \ref{sec:rela}, we extend the analysis to continuous beams—first in an isolated ion column and subsequently in full PIC simulations with self-consistent nonlinear wakes—investigating the emergence and characteristics of the saturated tilt in the nonrelativistic and relativistic ion-motion regimes, respectively, and revealing that the stronger nonlinear focusing forces in the relativistic regime lead to a substantially smaller saturated tilt. Finally, Sec.~\ref{sec:dis} summarizes our findings and discusses the implications of this tilt amplification during beam extraction and transport.

\section{\label{sec:level1}Theoretical model of the hosing instability with ion motion}
\begin{figure}
\centering
\includegraphics[width=1.0\linewidth]{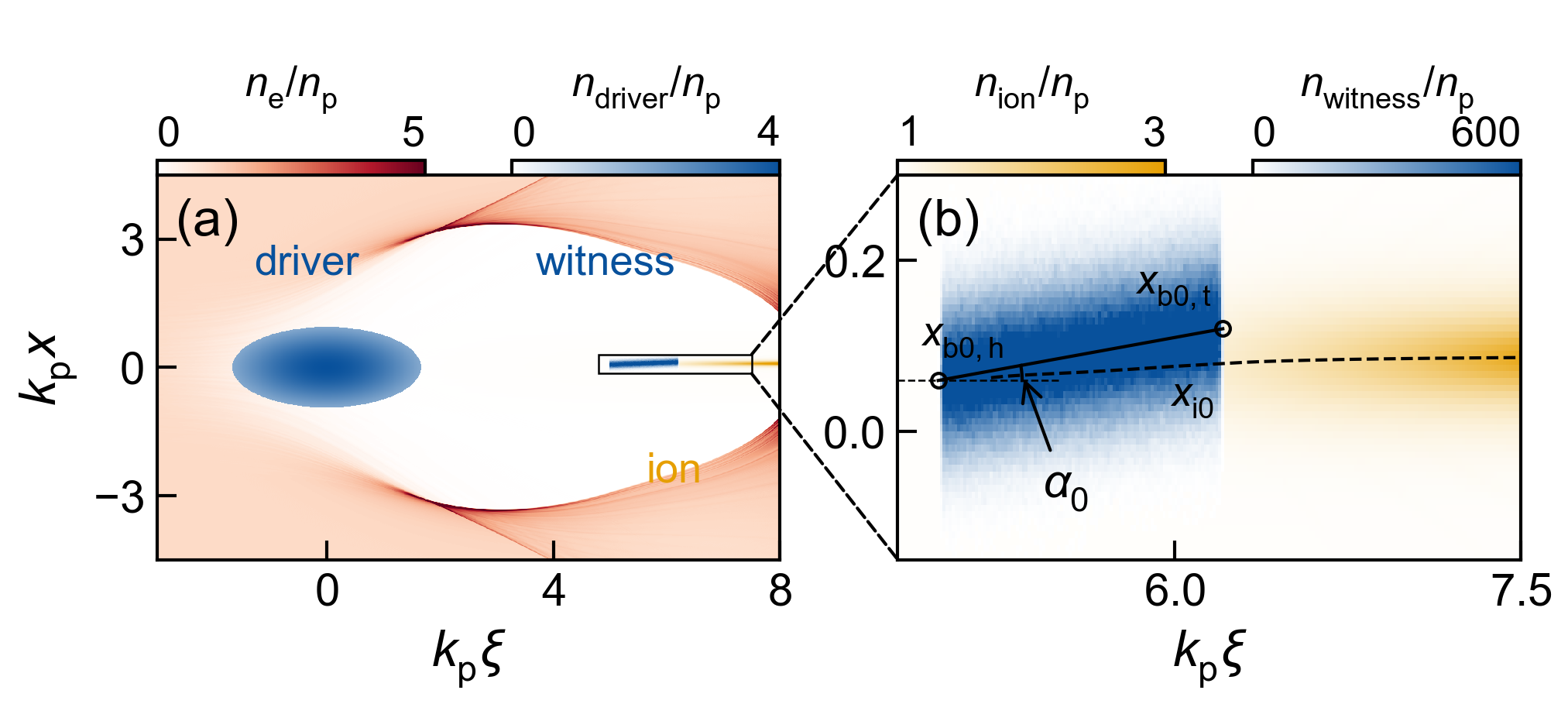}
\caption{\label{fig:Schematic} Schematic of the witness-beam HI seeded by an initial transverse tilt in the presence of ion motion. (a) Spatial density distributions of the plasma electrons ($n_\mathrm{e}/n_\mathrm{p}$, red-orange), the driver beam ($n_\mathrm{driver}/n_\mathrm{p}$), the witness beam ($n_\mathrm{witness}/n_\mathrm{p}$), and the perturbed plasma ions ($n_\mathrm{ion}/n_\mathrm{p}$, yellow) at the plasma entrance (the driver and witness beams are displayed using the same blue colormap on different scales). (b) Enlarged view showing the witness electron beam and the perturbed plasma ion column. The solid black line marks the tilted witness-beam centroid with head offset $x_\mathrm{b0,h}$, tail offset $x_\mathrm{b0,t}$, and initial tilt angle $\alpha_0$. The dashed curve traces the transverse centroid of the perturbed plasma ions $x_\mathrm{i0}$.}
\end{figure}

As illustrated in Fig.~\ref{fig:Schematic}, we consider a witness electron beam accelerated within a nonlinear plasma wake driven by a preceding drive electron beam. In the linear regime of the HI, the coupled equations governing the transverse centroids of the witness beam ($x_\mathrm{b}$) and the wake channel ($x_\mathrm{c}$) are given by \cite{PhysRevLett.99.255001}
\begin{align}
    \partial_s^2 x_\mathrm{b} + k_\beta^2 x_\mathrm{b} &= k_\beta^2 x_\mathrm{c}, \label{eq:beam}\\
    \partial_\xi^2 x_\mathrm{c} + c_rc_\psi k_0^2 x_\mathrm{c} &= c_r c_\psi k_0^2 x_\mathrm{b},
\end{align}
where $k_\beta=\frac{k_\mathrm{p}}{\sqrt{2\gamma}}$ is the betatron wavenumber of the beam with Lorentz factor $\gamma$, and $k_0=\frac{k_\mathrm{p}}{\sqrt{2}}$. The dimensionless coefficients $c_r, c_\psi \lesssim 1$ account for the axial variation of the wake radius and the relativistic mass increase of the plasma sheath electrons, respectively \cite{PhysRevLett.99.255001}. The plasma wavenumber is defined as $k_\mathrm{p} = \frac{\omega_\mathrm{p}}{c}$, where $\omega_\mathrm{p} = \sqrt{\frac{n_\mathrm{p} e^2}{ m \epsilon_0}}$ is the plasma frequency, $n_\mathrm{p}$ is the unperturbed plasma density, $e$ and $m$ are the electron charge and mass, and $\epsilon_0$ is the vacuum permittivity. The system is described using the comoving coordinates $(s, \xi)$, where $s$ denotes the propagation distance through the plasma and $\xi \equiv ct - z$ represents the co-moving longitudinal position. For simplicity, the adiabatic energy gain of the witness beam during acceleration is neglected.

For typical PBA-related parameters, the HI develops in the ``short-beam limit'' characterized by $k_\beta s \gg k_0 \xi$. In this regime, the asymptotic solution of the coupled equations yields exponential growth of both $x_\mathrm{b}$ and $x_\mathrm{c}$ predominantly along the propagation coordinate $s$ \cite{Geraci2000PoP}. Specifically, for a uniform initial offset $x_\mathrm{b0}$, the beam centroid evolves as $x_\mathrm{b}(\xi,s)\approx 0.263 \frac{x_\mathrm{b0}}{A^{1/2}}\mathrm{e}^A \cos\left( k_\beta s - \frac{A}{\sqrt{3}} + \frac{\pi}{12}\right)$, where $A=\frac{3^{3/2}}{4}[(k_\beta s)(k_0\xi)^2]^{1/3}$. Alternatively, for an initial tilt offset $\alpha_0=\frac{\mathrm{d}x_\mathrm{b0}}{\mathrm{d}\xi}$, $x_\mathrm{b}(\xi,s)\approx 0.341 \frac{\alpha_0 \xi}{A^{3/2}}\mathrm{e}^A \cos\left( k_\beta s - \frac{A}{\sqrt{3}} + \frac{\pi}{4}\right)$.

Equation~\eqref{eq:beam} needs to be modified when incorporating the effects of ion motion. Since a general analytical description of ion dynamics is intractable, we consider a simplified scenario as an illustrative model. We assume that the ion motion is driven exclusively by the witness beam and that the ions remain nonrelativistic. As the ions are attracted toward the axis by the transverse space-charge force of the beam, the transverse wakefield is modified to $eW_x = \frac{eE_0 k_\mathrm{p}}{2}(x-x_\mathrm{c}) + F_{x,\mathrm{NL}}$, where the first term represents the linear wakefield, and the second term,
\begin{align}
    F_{x,\mathrm{NL}} = eZ_\mathrm{i} \frac{m}{M_\mathrm{i}} k_\mathrm{p}^2 \int_{\xi_\mathrm{h}}^{\xi} \mathrm{d}\xi' \, (\xi-\xi') E_{\mathrm{b},x}(\xi',x,y),\label{eq:F_NL}
\end{align}
represents the nonlinear focusing force induced by ion motion \cite{BenedettiPhysRevAccelBeams.20.111301}. Here, $E_{\mathrm{b},x}$ is the beam space-charge field, and $\xi_\mathrm{h}$ denotes the longitudinal position of the beam head. The parameters $Z_\mathrm{i}$ and $M_\mathrm{i}$ denote the ion charge state and ion mass, respectively.

Following Ref.~\cite{PhysRevLett.121.264802}, the modified equation governing the beam centroid can be formulated as
\begin{align}
    &\partial_s^2 x_\mathrm{b} + k_\beta^2 \left[ 1 + \frac{\Omega_\mathrm{b}^2}{c^2 x_\mathrm{b}} \int_{\xi_\mathrm{h}}^{\xi} \mathrm{d} \xi' \, (\xi-\xi') \frac{x_\mathrm{b}(\xi)-x_\mathrm{b}(\xi')}{1+\sigma_x^2(\xi')/\sigma_x^2(\xi)} \right] x_\mathrm{b} \notag \\
    &= k_\beta^2 x_\mathrm{c}, \notag
\end{align}
where the beam is assumed to have a transversely Gaussian profile, a small tilt, and a uniform current $I_\mathrm{b}$. Here, $\Omega_\mathrm{b} = \sqrt{n_\mathrm{b} Z_\mathrm{i} e^2 / (M_\mathrm{i}\epsilon_0)}$ is the ion plasma frequency associated with the beam density \cite{PhysRevLett.118.244801}, and $n_\mathrm{b} = I_\mathrm{b}/(2\pi \sigma_x^2 e c)$ is the peak beam density. Assuming that the transverse beam size is longitudinally invariant, i.e., $\sigma_x(\xi) = \mathrm{const.}$, this equation simplifies to
\begin{align}
    &\partial_s^2 x_\mathrm{b} + k_\beta^2 \left\{ 1 + \frac{\Omega_\mathrm{b}^2}{2c^2 x_\mathrm{b}} \int_{\xi_\mathrm{h}}^{\xi} \mathrm{d} \xi' \, (\xi-\xi') [x_\mathrm{b}(\xi)-x_\mathrm{b}(\xi')] \right\} x_\mathrm{b} \notag \\
    &= k_\beta^2 x_\mathrm{c}. \label{eq:beam_ion}
\end{align}

If the beam is aligned parallel to the $\xi$ axis, the integral over $\xi'$ identically vanishes; in this case, the centroid dynamics remain unaltered by the ions, and the HI develops as in the immobile-ion regime. However, if the beam is tilted—either as an initial condition or through the growth of the HI—the integral becomes non-zero and $\xi$-dependent. This induced axial dependence of the focusing force was demonstrated in Ref.~\cite{PhysRevLett.121.264802} to be a key mechanism by which ion motion suppresses the HI.

Along a linearly tilted beam, the resulting relative variation of $k_\beta$ can be estimated as
\begin{align}
    \frac{\Delta k_\beta}{k_\beta} \sim \Lambda_\mathrm{ion} \frac{\Delta x_\mathrm{b}}{x_\mathrm{b}}, \label{eq:Deltakbeta}
\end{align}
where $\Delta x_\mathrm{b} = \alpha L_\mathrm{b}$ represents the head-to-tail variation in transverse centroid position, with $\alpha$ being the tilt angle and $L_\mathrm{b}$ the beam length. The dimensionless parameter $\Lambda_\mathrm{ion} = (\Omega_\mathrm{b} L_\mathrm{b} / c)^2$ characterizes the strength of the ion motion \cite{PhysRevLett.121.264802}, with $\Lambda_\mathrm{ion} \lesssim 1$ and $\Lambda_\mathrm{ion} \gg 1$ corresponding to the nonrelativistic and relativistic limits, respectively.

\section{Intra-slice phase-mixing caused by ion motion}\label{sec:two_slice}
Before discussing the role of ion motion in the HI, we consider a witness beam propagating through an ion column centered at $x=y=0$ and surrounded by a neutralizing, stationary electron sheath~\cite{PhysRevLett.118.244801}. In this configuration, the ion column provides a linear focusing wakefield, while the coupling between the oscillating beam and the nonlinear wake is removed. This is equivalent to setting $x_\mathrm{c}=0$ in Eq.~\eqref{eq:beam_ion}, thereby isolating the effect of ion motion on the betatron oscillation. We analyze this isolated ion motion effect using a two-slice model, with the normalized longitudinal beam distribution given by $g_\parallel(\xi)=\frac{1}{2}\left[\delta(\xi-\xi_\mathrm{h})+\delta(\xi-\xi_\mathrm{t})\right]$, where $\xi_\mathrm{t}$ denotes the tail slice position. The head-slice electrons attract the background ions, producing a nonuniform ion density distribution at the tail slice and thereby inducing a nonlinear transverse force.

Taking the $x$-direction as an example, the transverse motion of an electron in the tail slice is governed by
\begin{equation}
 \partial_s^2 x+k_\beta^2x=\frac{1}{\gamma m c^2}F_{x,\mathrm{NL}}(x-x_\mathrm{i}),
 \label{eq:x}
\end{equation}
where $x_\mathrm{i}(s)$ denotes the center of both the ion-density perturbation and the associated nonlinear force. Introducing the relative transverse coordinate $\tilde{x}=x-x_\mathrm{i}(s)$ gives
\begin{equation}
 \partial_s^2 \tilde{x} + k_\beta^2 \tilde{x} - \frac{1}{\gamma m c^2}F_{x,\mathrm{NL}}(\tilde{x})=- \partial_s^2 x_\mathrm{i} -k_\beta^2x_\mathrm{i}.
 \label{eq1:X}
\end{equation}
Since the betatron wavelength ($\frac{2\pi}{k_\beta}$) considered here is much longer than the plasma skin depth, the quasi-static approximation remains valid. Under this approximation, the ion response is local in the propagation coordinate $s$: at any given $s$, it is determined solely by the instantaneous beam distribution at that same $s$, independent of the beam distribution at earlier propagation distances.

In the two-slice model, the ion-density center coincides with the head-slice centroid, i.e., $x_\mathrm{i}(s)=x_\mathrm{b,h}(s)$ for $\xi_\mathrm{h} < \xi \leq \xi_\mathrm{t}$. The head-slice centroid satisfies $\partial_s^2 x_\mathrm{b,h} + k_\beta^2x_\mathrm{b,h}=0$. Thus, Eq.~\eqref{eq1:X} reduces to
\begin{equation}
 \partial_s^2 \tilde{x} + k_\beta^2 \tilde{x} - \frac{1}{\gamma m c^2}F_{x,\mathrm{NL}}(\tilde{x})=0.
 \label{eq2:X}
\end{equation}

This equation describes oscillatory motion in a stationary effective potential well, for which the single-particle Hamiltonian is conserved. The transverse motion of a tail-slice electron can therefore be decomposed into a regular betatron oscillation about $x=0$ and a nonlinear, generally nonsinusoidal oscillation about $x=x_\mathrm{i}(s)$. Because the nonlinear oscillation frequency is orbit-dependent in the $(\tilde{x}, \tilde{x}')$ phase space, electrons accumulate different betatron phases, resulting in intra-slice phase mixing~\cite{PhysRevLett.112.035003}, where $x^\prime = \frac{\mathrm{d}x}{\mathrm{d}s}$. This process eventually makes the phase distribution of the electrons nearly uniform and realigns the tail slice with the head slice~\cite{Lance2025PRL}.

This realignment, however, is accompanied by emittance growth of the tail slice. The normalized transverse emittance is defined as $\epsilon_{\mathrm{n},x}=\gamma\sqrt{ \langle (x-\langle x \rangle )^2 \rangle \langle(x'-\langle x'\rangle )^2\rangle - \langle (x-\langle x \rangle ) (x'-\langle x'\rangle )\rangle^2}$, where $\langle \rangle$ denotes the ensemble average over the electrons. Assuming that the slice is realigned, the saturated emittance for an initially matched beam is given by $\epsilon_{\mathrm{n},x}^\mathrm{s}= \epsilon_{\mathrm{n},x0} \left[ 1 + \frac{1}{2}\frac{(x_\mathrm{b0,t}-x_\mathrm{i0})^2}{\sigma_{x0}^2} \right],$ following the formalism derived in Ref.~\cite{PhysRevAccelBeams.22.051302}, although the phase mixing considered therein arises from a finite energy spread. Here, this expression remains valid under the assumption that the nonlinear force introduces only a small distortion to the phase-space trajectories of the electrons.

In contrast to the phase mixing driven by a finite beam energy spread~\cite{PhysRevAccelBeams.22.051302}, the nonlinear force induced by ion motion couples the electron dynamics in the two transverse directions, enabling resonant energy exchange between the two planes. For the nonlinear force considered here, which is axisymmetric with respect to the ion perturbation center $(\tilde{x}=0, y=0)$, the betatron oscillations in the two transverse directions are approximately frequency-matched for each particle~\cite{PhysRevLett.133.265003}. Assuming complete interplane mixing after a sufficiently long propagation distance, the offset-induced emittance growth is shared equally between the two planes. Thus, for equal initial transverse emittances ($\epsilon_{\mathrm{n},x0}=\epsilon_{\mathrm{n},y0}$), the saturated emittances satisfy
\begin{equation}
  \frac{\epsilon_{\mathrm{n},x}^{\mathrm{s}}}{\epsilon_{\mathrm{n},x0}}
  = \frac{ \epsilon_{\mathrm{n},y}^{\mathrm{s}}}{\epsilon_{\mathrm{n},y0}}
  \approx  1+\frac{\Delta x_\mathrm{b0}^2}{4\sigma_{x0}^2},
  \label{eq:epsilon_sat}
\end{equation}
where $\Delta x_\mathrm{b0} \equiv x_\mathrm{b0,t}-x_\mathrm{i0} = x_\mathrm{b0,t} - x_\mathrm{b0,h}$, and the second equality holds in the two-slice model since $x_\mathrm{i0}=x_\mathrm{b0,h}$.

To illustrate this phase-mixing mechanism, we numerically solve Eq.~\eqref{eq:x} for a monoenergetic two-slice electron beam, in which both the head and tail slices have transversely Gaussian profiles and a Lorentz factor of $\gamma=1000$. The parameters are chosen as follows: plasma density $n_\mathrm{p}=10^{17}~\mathrm{cm}^{-3}$, slice separation $\Delta\xi=1.19\,k_\mathrm{p}^{-1}~(20~\mu\mathrm{m})$, charge in each slice $Q=567~\mathrm{pC}$, and initial normalized emittances $\epsilon_{\mathrm{n},x0}=\epsilon_{\mathrm{n},y0}=0.07\,k_\mathrm{p}^{-1}~(1.18~\mu\mathrm{m})$. The beam is initially matched to the linear focusing force of the background ion column with a beta function of $\beta=\sqrt{2\gamma}\,k_\mathrm{p}^{-1}\approx 44.7\,k_\mathrm{p}^{-1}~(0.75~\mathrm{mm})$~\cite{xu2016matching}, yielding rms transverse beam sizes of $\sigma_{x0}=\sigma_{y0}=0.056\,k_\mathrm{p}^{-1}~(0.94~\mu\mathrm{m})$ and rms divergences of $\sigma_{x'0}=\sigma_{y'0}\approx 1.3~\mathrm{mrad}$. These results are further validated using the three-dimensional quasi-static PIC code QuickPIC~\cite{QuickPIC2006, an2013improved}. In these simulations, the head and tail slices are modeled as Gaussian bunches with an rms longitudinal size of $\sigma_z=0.015\,k_\mathrm{p}^{-1}~(0.25~\mu\mathrm{m})\ll\Delta\xi$. The initial $y$-centroids of both slices are set to zero. The detailed PIC simulation setup is provided in Appendix~A.

\begin{figure}[htbp]
	\centering
    \includegraphics[width=0.5\textwidth]{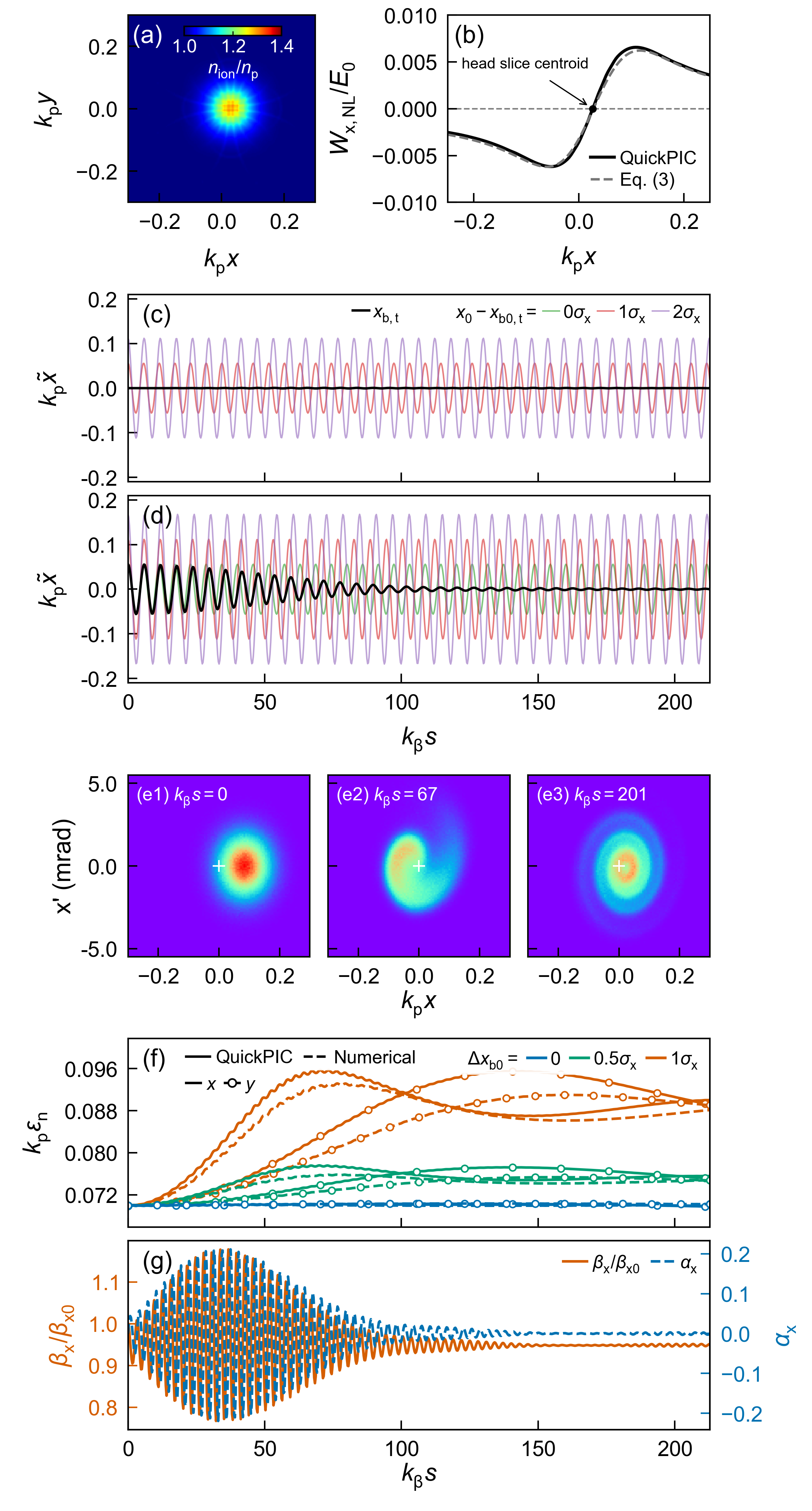}
	\caption{Effects of nonrelativistic ion motion on the transverse dynamics of tail-slice electrons in a two-slice model. Panels (a), (b), (d), and (e1)--(e3) correspond to the tilted beam case with $x_{\mathrm{b0,h}}=0.5\sigma_x$ and $x_{\mathrm{b0,t}}=1.5\sigma_x$. (a) Simulated ion-density distribution at the tail slice. (b) Simulation and theoretical profiles of the ion-motion-induced nonlinear force along $y=0$. (c),(d) Numerical oscillations of the tail-slice centroid (thick black line) and three representative tail-slice electrons (thin colored lines) for the untilted beam ($x_{\mathrm{b0,h}}=x_{\mathrm{b0,t}}=0.5\sigma_x$) and the tilted beam, respectively. (e1)--(e3) Transverse phase-space distributions at three propagation distances in simulations. The color scale ranges from purple (minimum) to red (maximum). (f) Tail-slice normalized emittance evolution for the three cases with $x_{\mathrm{b0,h}}=0.5\sigma_x$.
    (g) Tail-slice Twiss parameter evolution for $x_{\mathrm{b0,h}}=0.5\sigma_x$ and $x_{\mathrm{b0,t}}=1.5\sigma_x$.  }
	\label{fig:2slice-nonre}
\end{figure}

The ion-density distribution at the tail slice for $x_{\mathrm{b0,h}}=0.5\sigma_x$ and $x_\mathrm{b0,t}=1.5\sigma_x$ is shown in Fig.~\ref{fig:2slice-nonre}(a), and the corresponding nonlinear force profile along $y=0$ is depicted in Fig.~\ref{fig:2slice-nonre}(b), where the PIC simulation result agrees well with that given by Eq.~\eqref{eq:F_NL}. The transverse extent of the nonlinear force region is comparable to the beam spot size. For the parameters considered here, the ion response remains weak and nonrelativistic. 

Figure~\ref{fig:2slice-nonre}(c) shows the evolution of the relative coordinate $\tilde{x}$ for three representative tail-slice electrons in the untilted case, where $x_{\mathrm{b0,h}}=x_{\mathrm{b0,t}}=0.5\sigma_x$. The electrons are initialized at transverse positions $x_0-x_\mathrm{b0,t}=0$, $\sigma_x$, and $2\sigma_x$ with zero initial transverse divergence ($x'_0=0$), and their trajectories are confined to the $y=0$ plane. The nonlinear force clearly introduces an amplitude-dependent spread in the betatron frequencies, causing the oscillation phases of individual electrons to progressively diverge. The thick black line represents the relative slice centroid, $\tilde{x}_\mathrm{b}$, which remains zero in this untilted configuration.

For the tilted beam with $x_{\mathrm{b0,h}}=0.5\sigma_x$ and $x_{\mathrm{b0,t}}=1.5\sigma_x$, phase mixing leads to damping of the relative centroid oscillation, as indicated by the thick black line in Fig.~\ref{fig:2slice-nonre}(d), while individual electrons undergo undamped oscillations in the co-moving frame. Because the nonlinear force associated with this mild ion motion is weak, approximately 15 betatron oscillation periods are required to damp the relative centroid offset to zero ($\tilde{x}_\mathrm{b} \approx 0$).

Figures~\ref{fig:2slice-nonre}(e1)--\ref{fig:2slice-nonre}(e3) display the transverse phase-space distribution of the tail slice for the tilted case at $k_\beta s=0$, $67$, and $201$, respectively. Initially, the slice is matched to the unperturbed linear focusing force. The orbit-dependent betatron frequencies subsequently induce phase-space filamentation, as shown in Fig.~\ref{fig:2slice-nonre}(e2). By $k_\beta s=201$, the phase-space distribution has evolved into a nearly matched, quasi-stationary state under the total focusing potential, and the slice oscillates collectively with the ion-density center.

The evolution of the tail-slice emittance is shown in Fig.~\ref{fig:2slice-nonre}(f). The untilted case exhibits negligible emittance growth in both transverse directions, as indicated by the blue lines. For the tilted cases, however, the $x$-direction emittance $\epsilon_{\mathrm{n},x}$ grows rapidly, reaching its maximum at $k_\beta s \approx 70$ and subsequently exhibiting small oscillations about a saturated level. The $y$-direction emittance $\epsilon_{\mathrm{n},y}$ also increases and reaches its maximum at $k_\beta s \approx 140$, followed by weak oscillations around its saturated value. The saturated emittances in the two tilted cases are in excellent agreement with the analytical predictions of Eq.~\eqref{eq:epsilon_sat}: $0.074\,k_\mathrm{p}^{-1}$ for $\Delta x_\mathrm{b0}=0.5\sigma_{x}$ and $0.088\,k_\mathrm{p}^{-1}$ for $\Delta x_\mathrm{b0}=\sigma_{x}$. The evolution of the slice Twiss parameters $\beta_x$ and $\alpha_x$ is shown in Fig.~\ref{fig:2slice-nonre}(g). Because the nonlinear force is weak compared with the background linear focusing force, the $\beta_x$ function remains approximately unchanged after the relative centroid offset is nearly completely damped, with $\alpha_x$ approaching zero. Overall, the QuickPIC simulations and numerical solutions of Eq.~\eqref{eq:x} show excellent agreement in the centroid dynamics, phase-space evolution, and emittance growth.

\begin{figure}[!tbp]
\centering
\includegraphics[width=1.0\linewidth]{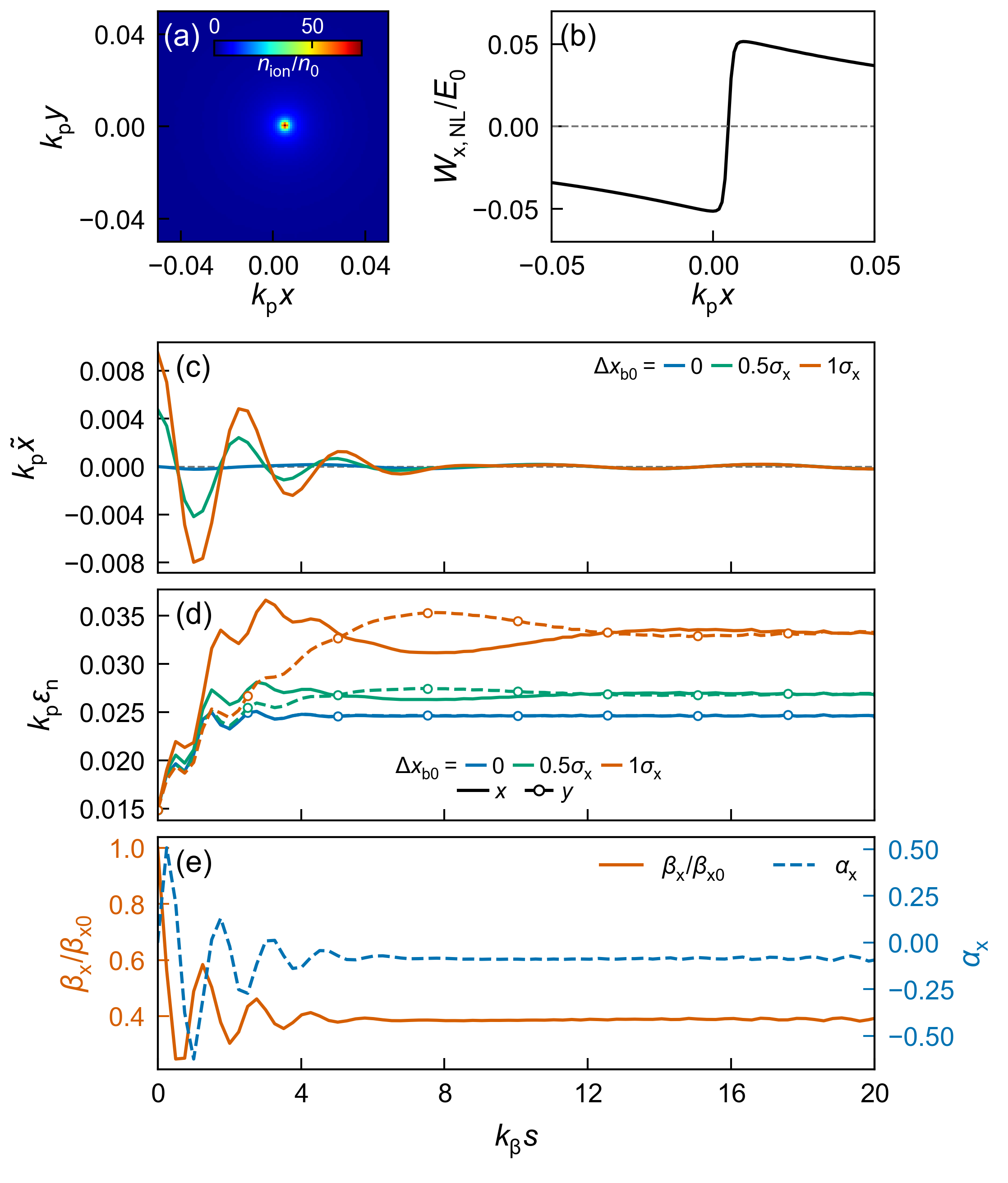}
\caption{\label{fig:two-slice-rela} Effects of relativistic ion motion on the transverse dynamics of tail-slice electrons in the two-slice model. Panels (a), (b), and (e) correspond to the tilted beam case with $x_{\mathrm{b0,h}}=0.5\sigma_x$ and $x_{\mathrm{b0,t}}=1.5\sigma_x$ ($\Delta x_{\mathrm{b0}}=\sigma_x$). (a) Simulated transverse ion-density distribution at the tail slice. (b) Nonlinear transverse force profile in the $y=0$ plane. (c), (d) Evolution of (c) the relative tail-slice centroid $\tilde{x}_\mathrm{b}$ and (d) the normalized emittance for three initial offsets ($\Delta x_{\mathrm{b0}}=0, 0.5\sigma_x, \sigma_x$) with $x_{\mathrm{b0,h}}=0.5\sigma_x$. (e) Evolution of the tail-slice Twiss parameters $\beta_x$ and $\alpha_x$ for $\Delta x_{\mathrm{b0}}=\sigma_x$.}
\end{figure}

To drive the ion motion into the relativistic regime, we increase the head-slice charge to $1.33~\mathrm{nC}$ and set the slice separation to $\Delta \xi=2\,k_\mathrm{p}^{-1}~(33.7~\mu\mathrm{m})$. The electron beam has a Lorentz factor of $\gamma=49000$ ($25~\mathrm{GeV}$) and initial normalized emittances of $\epsilon_{\mathrm{n},x0}=\epsilon_{\mathrm{n},y0}=0.015\,k_\mathrm{p}^{-1}~(0.25~\mu\mathrm{m})$. The beam is initially matched to the linear focusing force of the background ion column, with $\sigma_{x0}=\sigma_{y0}\approx 0.01\,k_\mathrm{p}^{-1}~(0.16~\mu\mathrm{m})$, $\sigma_{x'0}=\sigma_{y'0}\approx 0.031~\mathrm{mrad}$, and $\beta_0 \approx 313\,k_\mathrm{p}^{-1}~(5.3~\mathrm{mm})$. 

In the regime of relativistic ion motion, the intense transverse electric field of the head slice pulls background ions inward from various initial radii, causing them to collapse toward the axis within the duration of the beam. As illustrated in Fig.~\ref{fig:two-slice-rela}(a), the ions are focused transversely into a high-density column whose transverse radius is much narrower than the beam spot size~\cite{PhysRevLett.118.244801}. At the tail slice, the peak ion density reaches $60n_\mathrm{p}$, and the nonlinear focusing gradient exhibits a sharp maximum at the location of this ion-density peak, as shown in Fig.~\ref{fig:two-slice-rela}(b). Consequently, the relative slice centroid approaches the equilibrium position $\tilde{x}=0$ within approximately two betatron periods [Fig.~\ref{fig:two-slice-rela}(c)], accompanied by rapid emittance growth that saturates over the same timescale [Fig.~\ref{fig:two-slice-rela}(d)]. Even for an untilted beam ($\Delta x_\mathrm{b0}=0$), the slice emittance grows due to phase-space filamentation and redistribution driven by the highly nonlinear force~\cite{PhysRevLett.118.244801}. We note that this baseline emittance growth can, in principle, be suppressed by matching the beam to the nonlinear focusing force initially~\cite{BenedettiPhysRevAccelBeams.20.111301, Benedetti2021PoP, Zhao2023PRAB}. For the tilted cases with $\Delta x_\mathrm{b0}=0.5\sigma_x$ and $\sigma_x$, the additional emittance growth induced by phase mixing, $\Delta \epsilon_{\mathrm{n},x}^\mathrm{s} \equiv \epsilon_{\mathrm{n},x}^\mathrm{s}(\Delta x_\mathrm{b0})-\epsilon_{\mathrm{n},x}^\mathrm{s}(0)$, retains its quadratic scaling with $\Delta x_\mathrm{b0}$, albeit with a proportionality coefficient slightly larger than that predicted by Eq.~\eqref{eq:epsilon_sat}. Meanwhile, the saturated emittance in the $y$ direction remains close to that in the $x$ direction. Furthermore, as shown in Fig.~\ref{fig:two-slice-rela}(e), the strong nonlinear focusing force substantially reduces the beta function of the tail slice to $\beta_x/\beta_{x0}\approx 0.4$, while the Twiss parameter $\alpha_x$ settles close to zero once the emittance has saturated.

\section{HI development under different initial misalignments: nonrelativistic regime\label{sec:nonrela}}
The preceding section demonstrated intra-slice phase mixing in the tail slice using a simplified two-slice model, in which the ion motion was driven solely by the head slice. In a realistic continuous beam, however, the ion response at any given slice is driven by the cumulative space-charge field of all preceding slices, while those slices simultaneously evolve under the perturbed ion column they have collectively induced. This self-consistent coupling substantially complicates both the ion dynamics and the transverse beam evolution. We thus perform three-dimensional QuickPIC simulations to investigate the transverse dynamics and the development of the HI under various initial misalignments between the driver and witness beams. 

For simplicity, we adopt the benchmark parameters from Ref.~\cite{PhysRevLett.121.264802}. Specifically, a non-evolving, tri-Gaussian driver with rms dimensions $\sigma_x=\sigma_y=0.8\,k_\mathrm{p}^{-1}~(13.5~\mu\mathrm{m})$, $\sigma_z=\sqrt{2}\,k_\mathrm{p}^{-1}~(23.8~\mu\mathrm{m})$, and a peak density of $n_\mathrm{d} = 4n_\mathrm{p}$ excites a fully nonlinear plasma wake in a preformed uniform plasma with $n_\mathrm{p}=10^{17}~\mathrm{cm}^{-3}$. This relatively low-density driver induces negligible motion of the background hydrogen ions. The witness beam has a flattop longitudinal current profile with length $L_\mathrm{b}=1.2\,k_\mathrm{p}^{-1}~(20.2~\mu\mathrm{m})$ and peak current $I_\mathrm{b}=I_\mathrm{A}$, where $I_\mathrm{A}=\frac{4\pi\varepsilon_0 m_e c^3}{e}\approx 17\,\mathrm{kA}$ is the Alfv\'en current. Its transverse distribution is identical to that specified in Sec.~\ref{sec:two_slice}, and its head is positioned $5\,k_\mathrm{p}^{-1}~(84.2~\mu\mathrm{m})$ behind the driver center. The corresponding ion-motion parameter $\Lambda_\mathrm{ion}\approx 0.5$ indicates nonrelativistic hydrogen-ion motion.

\begin{figure}[!htbp]
\centering
\includegraphics[width=1.0\linewidth]{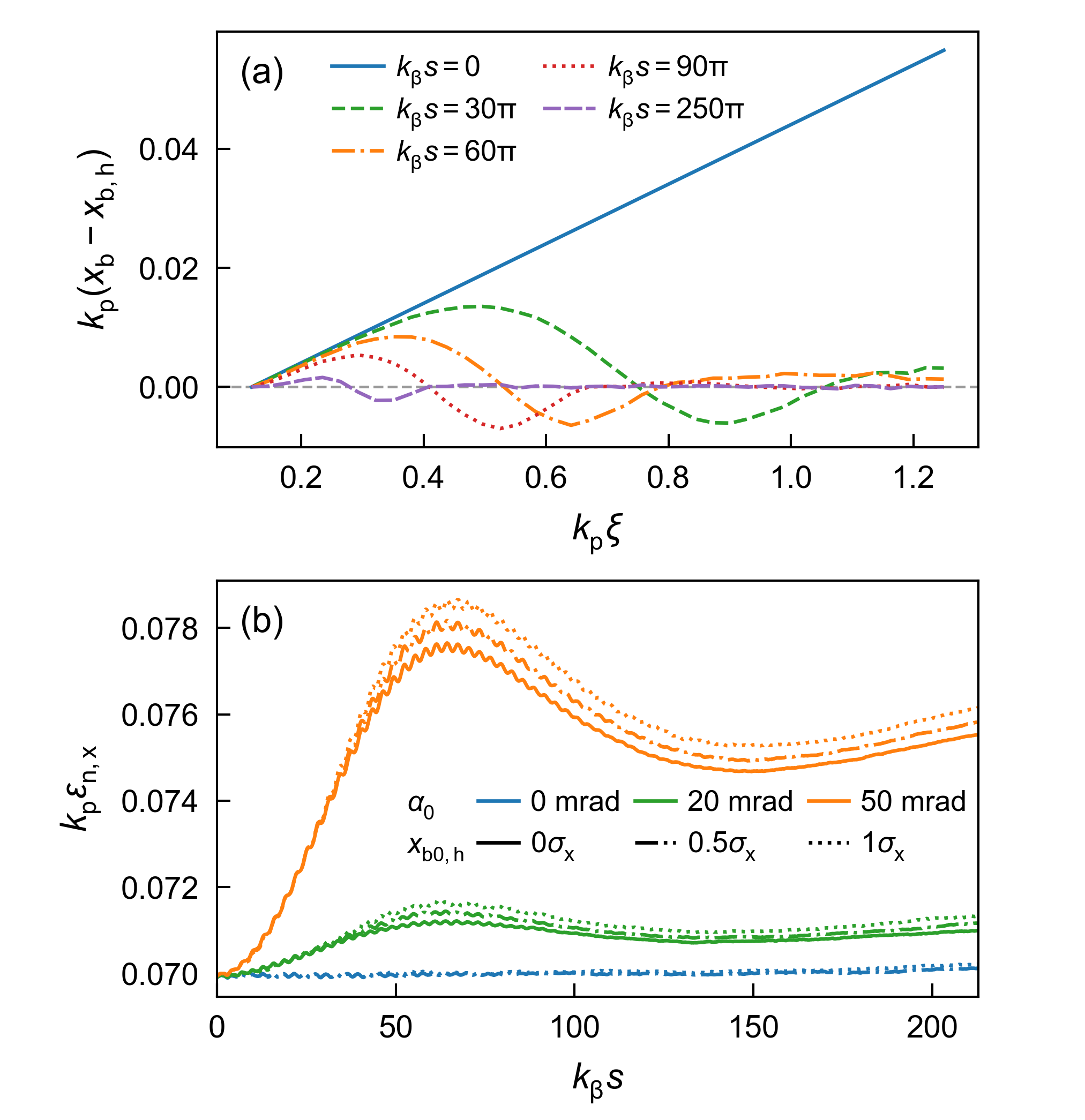}
\caption{\label{fig:phase_mixing} Witness-beam realignment and emittance growth during propagation in an ion column. (a) Beam-slice centroid profiles at various propagation distances for an initially tilted beam with $\alpha_0=50~\mathrm{mrad}$ and $x_{\mathrm{b0,h}}=0$. (b) Evolution of the tail-slice emittance under different initial beam conditions. The longitudinal thickness of the sampled tail slice is chosen to be $2~\mu\mathrm{m}$.}
\end{figure}

We first perform simulations of the witness beam propagating alone in an ion column. Figure~\ref{fig:phase_mixing}(a) illustrates the evolution of the slice centroid profile for a beam with an initially linear tilt, characterized by $\alpha_0=50~\mathrm{mrad}$ and $x_{\mathrm{b0,h}}=0$. This relatively large initial tilt angle is deliberately chosen to render the beam dynamics visually distinct, whereas tilt angles typically encountered in electron beams from radio-frequency (RF) accelerators are substantially smaller. During propagation, slice-to-slice variations in the betatron frequency drive inter-slice dephasing, progressively distorting the initially linear profile, while intra-slice phase mixing damps the centroid oscillation amplitude of individual slices about the local ion centroid [green and orange curves in Fig.~\ref{fig:phase_mixing}(a)]. 

According to Eq.~\eqref{eq:beam_ion}, the ion centroid displacement depends on $\int_{\xi_{\mathrm{h}}}^{\xi}\mathrm{d}\xi'\,(\xi-\xi')\left[x_{\mathrm{b}}(\xi)-x_{\mathrm{b}}(\xi')\right]$. As the beam centroid profile becomes increasingly oscillatory along $\xi$, contributions to this integral undergo strong mutual cancellation, thereby suppressing the overall displacement of the perturbed ion centroid. Consequently, the ion centroid line gradually converges toward that of the beam head slice. Owing to the progressively stronger nonlinear force toward the rear of the bunch, slices near the beam tail are the first to realign with the beam head, as shown by the red dotted line in Fig.~\ref{fig:phase_mixing}(a). Subsequently, this realignment front propagates forward from the tail toward the head. By $s=250\pi k_\beta^{-1} \approx 0.59~\mathrm{m}$, the initial head-to-tail tilt has been largely removed, leaving most of the beam slices nearly aligned with the beam head, as indicated by the purple dashed line in Fig.~\ref{fig:phase_mixing}(a).

As indicated by the blue curves in Fig.~\ref{fig:phase_mixing}(b), the emittance degradation of the tail slice remains minimal for an initially untilted beam ($\alpha_0=0$). For initially tilted beams, the emittance growth scales approximately quadratically with the initial tilt angle (since $\Delta x_\mathrm{b0} \propto \alpha_0$) and is largely insensitive to the initial head offset, in excellent agreement with the prediction of the two-slice model [Eq.~\eqref{eq:epsilon_sat}]. Although not shown here, the $y$-direction emittances $\epsilon_{\mathrm{n},y}$ exhibit an evolution analogous to that observed in the two-slice model [Fig.~\ref{fig:2slice-nonre}(f)], with their saturated values being very close to the corresponding $x$-direction emittances $\epsilon_{\mathrm{n},x}^\mathrm{s}$.

\begin{figure}[!htbp]
\centering
\includegraphics[width=1.0\linewidth]{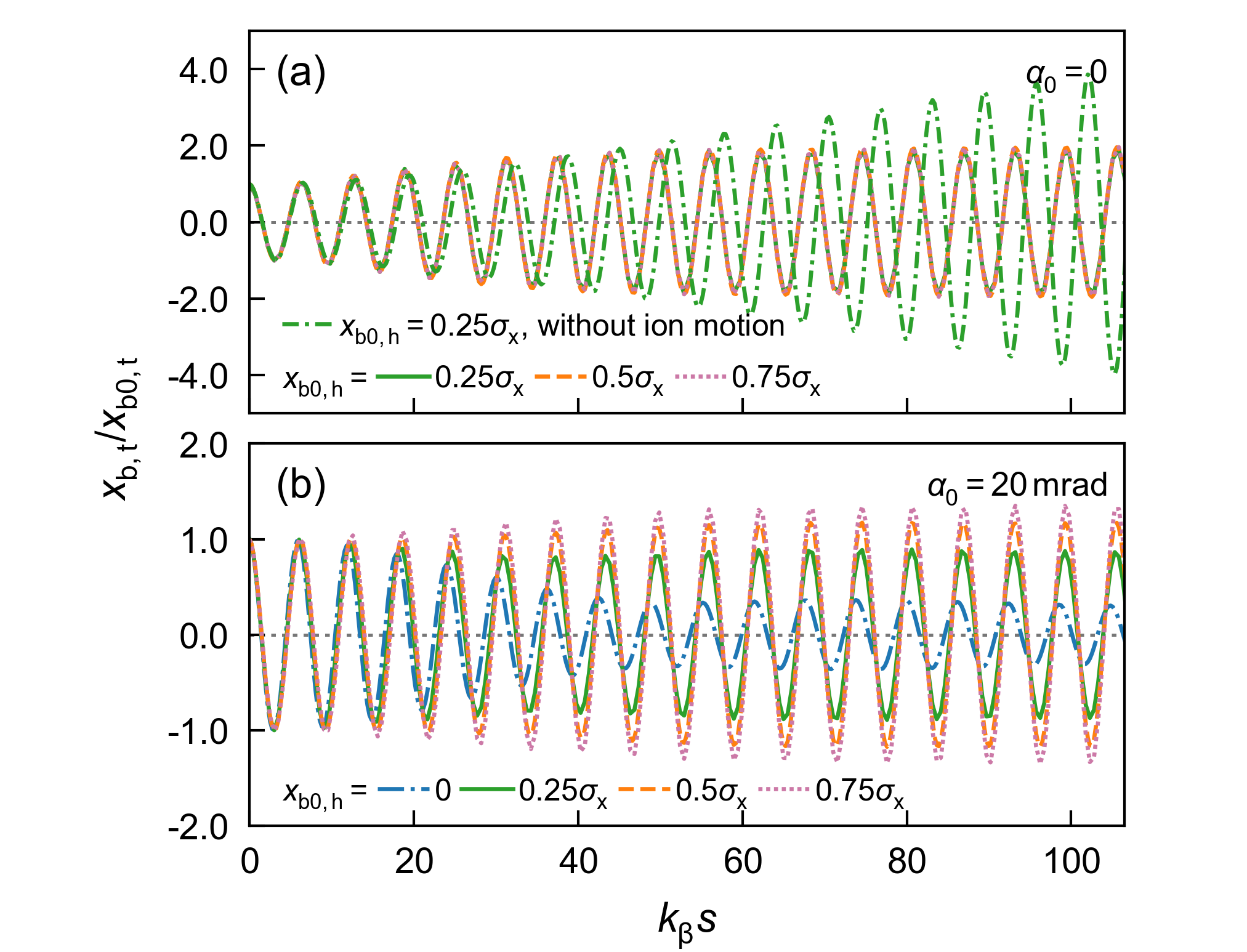}
\caption{\label{fig:HI} Full simulations of HI development in the nonrelativistic ion-motion regime. Evolution of the normalized tail-slice centroid oscillation amplitude, $x_{\mathrm{b,t}}/x_{\mathrm{b0,t}}$, across various initial head offsets $x_{\mathrm{b0,h}}$ for (a) an initially untilted witness beam ($\alpha_0=0$) and (b) an initially tilted witness beam with $\alpha_0=20~\mathrm{mrad}$.}
\end{figure}

We then perform full simulations in which both the driver and the witness beam propagate self-consistently in a uniform plasma. Following the approach in Ref.~\cite{PhysRevLett.121.264802}, the acceleration of the witness beam is disabled to exclude its effect on the HI. As shown in Fig.~\ref{fig:HI}(a), for an initially untilted witness beam, the normalized oscillation amplitude of the tail centroid, $x_{\mathrm{b,t}}/x_{\mathrm{b0,t}}$, exhibits identical growth rates across all tested initial offsets. Over the first two betatron periods, the tail centroid evolution is virtually indistinguishable from that without ion motion, because an untilted beam induces no axially varying ion centroid displacement, leaving the axial betatron frequency uniform. As the HI develops, the oscillation amplitude of the tail grows while that of the head remains constant, thereby dynamically tilting the beam. This emergent tilt, in turn, drives an axially dependent ion perturbation that progressively increases the betatron frequency toward the beam tail. Once a sufficient betatron phase difference accumulates between the tail and the head, the resonant coupling driving the instability is disrupted, effectively suppressing further growth of the tail centroid oscillation.

For an initially tilted witness beam, the axially dependent ion motion alters the tail betatron frequency right from the onset, which is expected to mitigate the HI immediately. Figure~\ref{fig:HI}(b) illustrates the transverse dynamics for an initial tilt of $\alpha_0=20~\mathrm{mrad}$. As is evident, the initial growth rate of $x_{\mathrm{b,t}}/x_{\mathrm{b0,t}}$ is substantially weaker than that for the untilted case. With increasing initial head offset $x_{\mathrm{b0,h}}$, the background wakefield focusing force (which scales linearly with the absolute offset from the axis) becomes dominant over the local nonlinear force perturbation induced by the ion motion. Consequently, the relative frequency shift between the head and tail decreases, rendering the early-stage suppression of the HI less effective at larger $x_{\mathrm{b0,h}}$.

\begin{figure}[!htbp]
\centering
\includegraphics[width=1.0\linewidth]{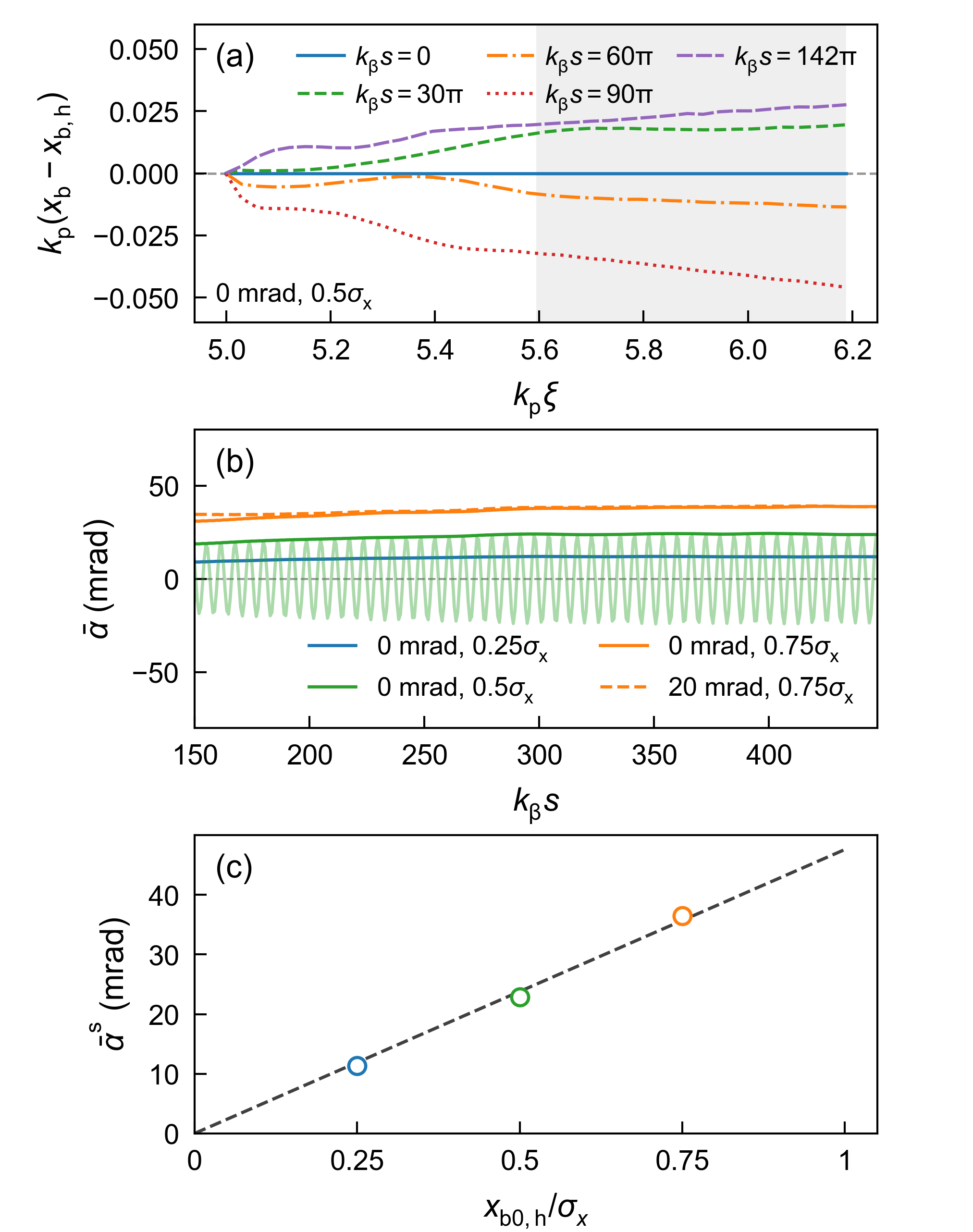}
\caption{\label{fig:fig6} Emergence of a dynamically tilted beam state in full simulations with nonrelativistic ion motion. (a) Witness-beam slice-centroid profiles at various propagation distances for an initially untilted beam ($\alpha_0=0,\,x_\mathrm{b0,h}=0.5\sigma_x$). (b) Evolution of the centroid tilt angle $\alpha$. For clarity, the rapid betatron oscillations are shown in full only for the case with $\alpha_0=0,\,x_\mathrm{b0,h}=0.5\sigma_x$, whereas only the oscillation envelopes are plotted for the other cases. (c) Dependence of the saturated tilt amplitude $\bar{\alpha}^\mathrm{s}$ on the initial beam head offset $x_\mathrm{b0,h}$.}
\end{figure}

We present the long-term evolution of the beam-slice centroid profile for $\alpha_0=0$ and $x_\mathrm{b0,h}=0.5\sigma_x$ in Fig.~\ref{fig:fig6}(a). Driven by the ongoing competition between HI-induced centroid amplification and ion-motion-induced realignment, the centroid profile differs markedly from that observed in Fig.~\ref{fig:phase_mixing}(a), where the HI is not included. Following an initial phase of irregular oscillatory distortion, an approximately linear centroid tilt progressively emerges along the trailing portion of the beam, as depicted by the orange, red, and purple curves. To quantify this emergent tilt, we perform a linear fit to the slice centroid profile over the trailing half of the beam [the shaded region in Fig.~\ref{fig:fig6}(a)] for $s \geq 150\,k_\beta^{-1} \approx 0.11~\mathrm{m}$. The evolution of the extracted tilt angle, $\alpha$, is shown by the green curve in Fig.~\ref{fig:fig6}(b). The angle $\alpha$ oscillates sinusoidally about zero with an envelope that saturates at a constant amplitude, denoted as $\bar{\alpha}^\mathrm{s}$. For clarity, only the oscillation envelopes are plotted for cases with different initial offsets $x_\mathrm{b0,h}$, confirming that each case asymptotically reaches a well-defined saturated state. Because $\bar{\alpha}^\mathrm{s}$ is governed by the dynamic equilibrium between ion-motion-induced phase mixing and HI-driven amplification, it becomes largely decoupled from the initial tilt angle $\alpha_0$. This decoupling is confirmed by comparing the two cases with identical head offset ($x_\mathrm{b0,h}=0.75\sigma_x$) but different initial tilts ($\alpha_0=0$ and $\alpha_0=20~\mathrm{mrad}$) in Fig.~\ref{fig:fig6}(b), both of which saturate at virtually the same amplitude. 

The saturated tilt oscillation amplitude, $\bar{\alpha}^\mathrm{s}$, for various initial beam-head offsets is summarized in Fig.~\ref{fig:fig6}(c). A linear fit relating $\bar{\alpha}^\mathrm{s}$ to $x_\mathrm{b0,h}$ yields
\begin{equation}
    \bar{\alpha}^\mathrm{s}\,[\mathrm{mrad}] \approx 53\,x_\mathrm{b0,h}\,[\mu\mathrm{m}],
    \label{eq:tilt_scaling}
\end{equation}
for the operating parameters considered here, where the proportionality coefficient is determined by the interplay between the ion-motion-induced nonlinear focusing force and the intrinsic HI growth rate.

\begin{figure}[!htbp]
\centering
\includegraphics[width=1.0\linewidth]{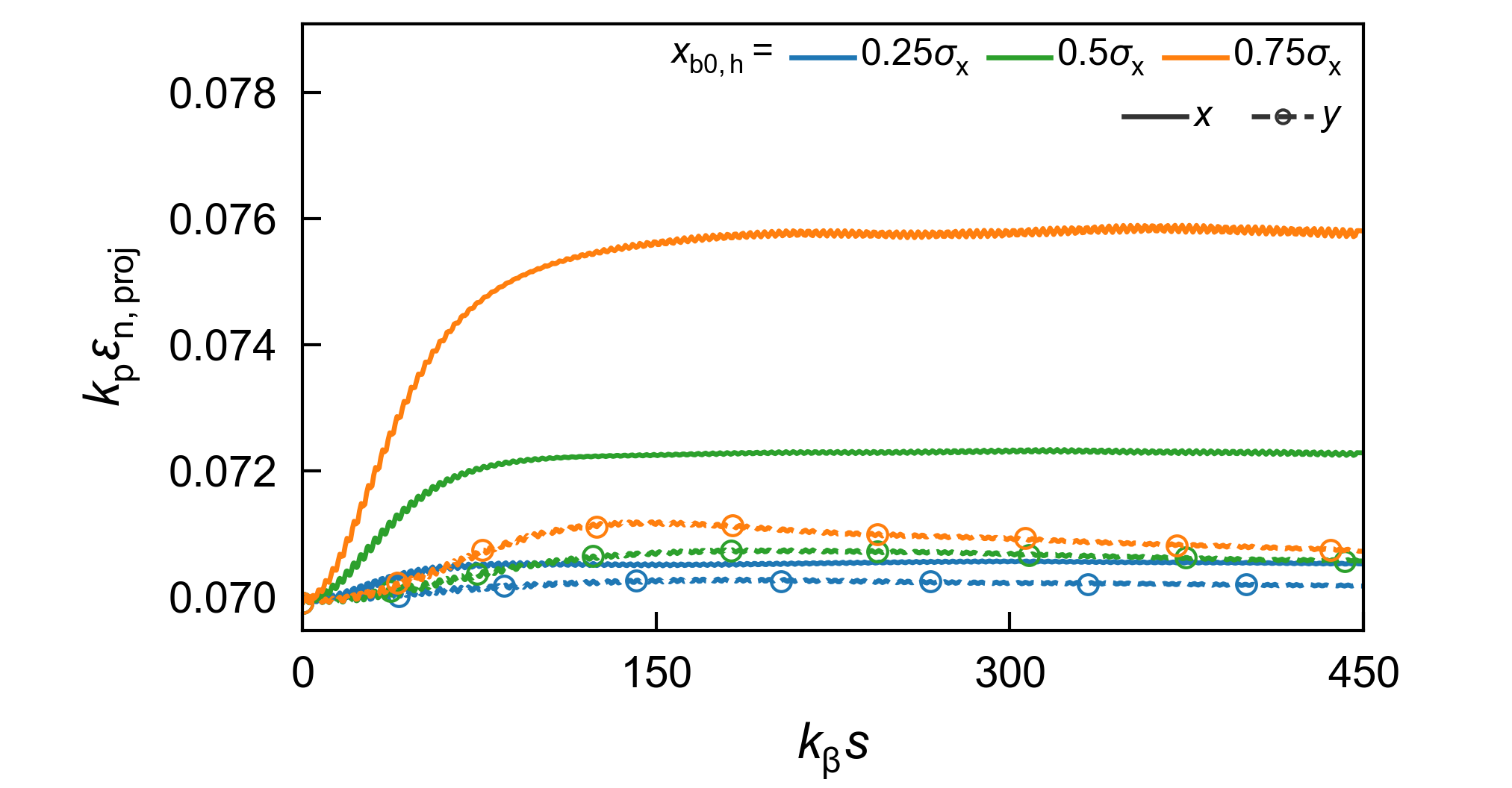}
\caption{\label{fig:Fig7} Evolution of the normalized projected witness-beam emittance in the instability direction ($x$, solid curves) and the orthogonal direction ($y$, dashed curves with markers) for various initial head offsets $x_{\mathrm{b0,h}}$ from full simulations with nonrelativistic ion motion. The beam is initially untilted ($\alpha_0=0$). }
\end{figure}

The presence of the HI substantially alters the evolution of the projected beam emittance compared with the case where only ion motion is considered. For an initially untilted beam propagating in an isolated ion column, both slice and projected emittance growth remain negligible [Fig.~\ref{fig:phase_mixing}(b)]. In the presence of the HI, however, the beam develops a dynamically oscillating tilt [Fig.~\ref{fig:fig6}], causing the slice centroids to exhibit a slice-dependent transverse displacement. This centroid spread across slices drives a phase-space shearing that inflates the projected emittance in the $x$ direction, where the HI develops (Fig.~\ref{fig:Fig7}). Because the saturated tilt amplitude scales linearly with the initial offset ($\bar{\alpha}^\mathrm{s}\propto x_\mathrm{b0,h}$), the resulting saturated projected-emittance growth scales approximately quadratically with the initial misalignment, $\Delta \epsilon_{x,\mathrm{proj}}^\mathrm{s} \propto x_\mathrm{b0,h}^2$, consistent with the centroid-dispersion contribution to projected emittance~\cite{mitchell2015generalslicemomentdecomposition} and as evidenced by the simulation curves in Fig.~\ref{fig:Fig7}. In contrast, the projected emittance growth in the orthogonal ($y$) direction remains substantially smaller, confirming that the severe projected degradation is primarily driven by the in-plane centroid tilt.

\section{HI development under different initial misalignments: relativistic regime\label{sec:rela}}

In this section, we extend the preceding analysis to the relativistic ion-motion regime. Following Ref.~\cite{PhysRevLett.121.264802}, the driver parameters and the longitudinal separation between the driver center and the witness-beam head remain identical to those used in the nonrelativistic cases. To achieve optimal beam loading that flattens the accelerating field~\cite{PhysRevLett.101.145002}, a trapezoidal current profile is adopted for the $25~\mathrm{GeV}$ witness beam, with head and tail currents of $27~\mathrm{kA}$ and $17~\mathrm{kA}$, respectively, and a beam length of $L_\mathrm{b}=2\,k_\mathrm{p}^{-1}\approx 33.7~\mu\mathrm{m}$. The transverse distribution of the witness beam is identical to that specified in Sec.~III. The corresponding ion-motion parameter, $\Lambda_\mathrm{ion} \sim 60 \gg 1$, indicates that the hydrogen-ion motion is deeply within the relativistic regime. These parameters are of direct relevance to future high-energy colliders based on beam-driven plasma wakefield accelerators~\cite{PhysRevLett.118.244801, Zhao2023PRAB, Lance2025PRL}.

\begin{figure}[!tbp]
\centering

\includegraphics[width=1\linewidth]{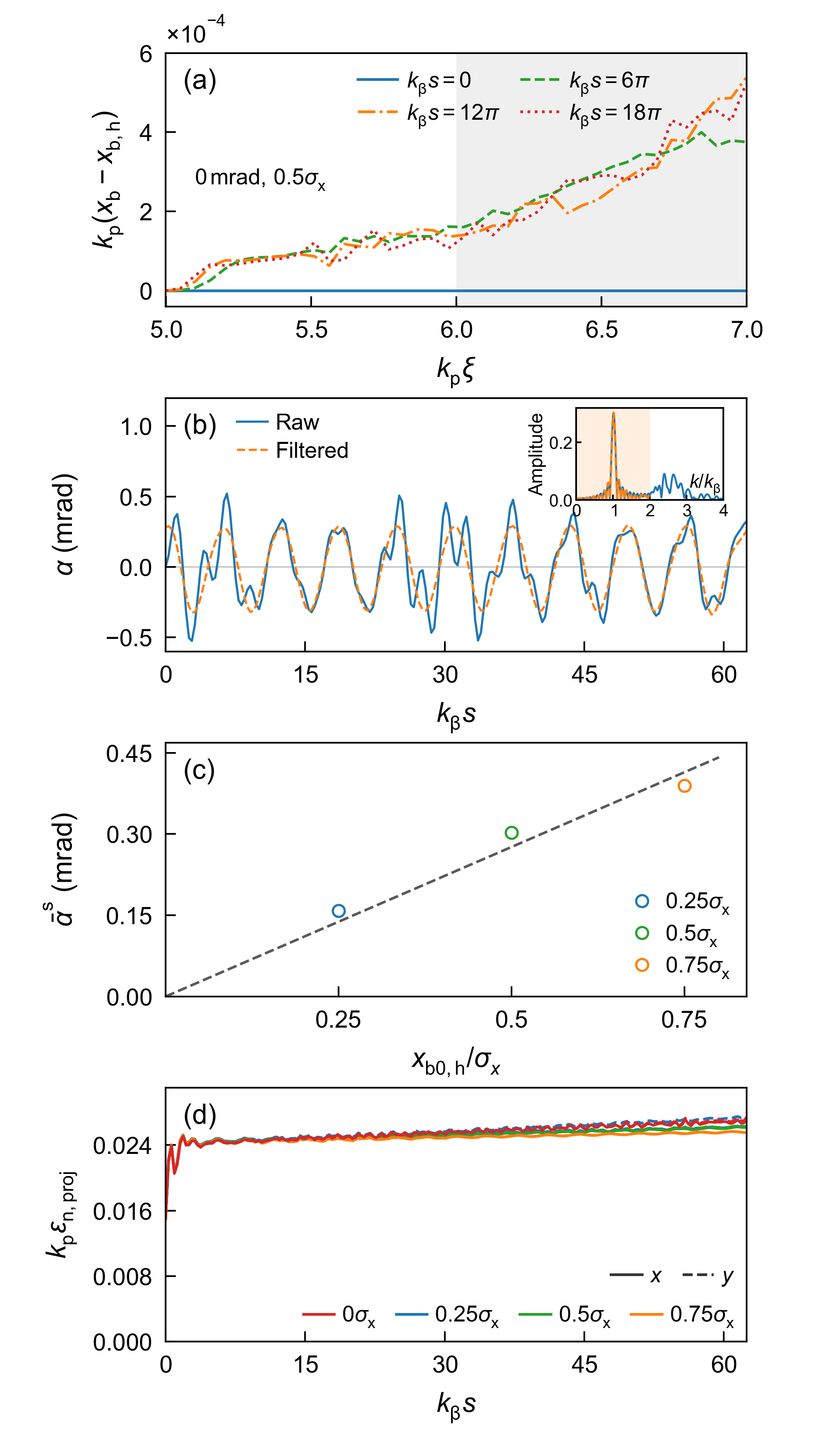}
\caption{\label{fig:rela-beam-twist} Emergence of a dynamically tilted beam state in full simulations with relativistic ion motion. (a) Witness-beam slice-centroid profiles at representative propagation distances for an initially untilted beam ($\alpha_0=0,\,x_\mathrm{b0,h}=0.5\sigma_x$). (b) Evolution of the centroid tilt angle $\alpha$ for the same case, extracted via a charge-weighted linear fit. The dashed curve shows the signal reconstructed within one $k_\beta$ of the fundamental betatron peak, with the corresponding amplitude spectrum and retained band shown in the inset. (c) Saturated tilt amplitude $\bar{\alpha}^\mathrm{s}$ as a function of the initial beam-head offset $x_\mathrm{b0,h}$. The dashed line is a linear fit constrained to the origin. (d) Evolution of the normalized projected emittance. }
\end{figure}

Figure~\ref{fig:rela-beam-twist}(a) presents the evolution of the beam-slice centroid profile for $\alpha_0=0$ and $x_\mathrm{b0,h}=0.5\sigma_x$ at representative propagation distances. The profiles tilt rapidly and closely overlap at $k_\beta s = 6\pi$, $12\pi$, and $18\pi$, exhibiting an approximately linear tilt along the trailing half of the beam, $6\leq k_\mathrm{p}\xi\leq 7$ [the shaded region in Fig.~\ref{fig:rela-beam-twist}(a)]. Because relativistic ion motion generates a much stronger nonlinear focusing force than in the nonrelativistic regime, a substantially smaller saturated tilt angle is sufficient to suppress the HI.

To quantify this emergent tilt, we extract $\alpha$ via a charge-weighted linear fit over the trailing half, as shown by the solid blue curve in Fig.~\ref{fig:rela-beam-twist}(b). Unlike the nearly sinusoidal oscillation observed in the nonrelativistic case [Fig.~\ref{fig:fig6}(b)], $\alpha$ exhibits pronounced anharmonic distortion originating from the highly nonlinear fields in the relativistic ion motion. The corresponding spatial frequency spectrum [inset of Fig.~\ref{fig:rela-beam-twist}(b)] displays appreciable spectral content at higher frequencies ($k/k_\beta \gtrsim 2$) alongside the fundamental betatron peak at $k/k_\beta \approx 1$. Applying a bandpass filter over $0 < k/k_\beta < 2$ isolates the fundamental betatron envelope [dashed orange curve in Fig.~\ref{fig:rela-beam-twist}(b)], from which the saturated tilt amplitude $\bar{\alpha}^\mathrm{s}$ is extracted. Figure~\ref{fig:rela-beam-twist}(c) summarizes $\bar{\alpha}^\mathrm{s}$ as a function of the initial beam-head offset. The saturated tilt amplitude increases monotonically with $x_\mathrm{b0,h}$, exhibiting a roughly linear trend over the examined range. A linear fit constrained to the origin (dashed line) yields a scaling of 
\begin{align}
    \bar{\alpha}^\mathrm{s}\,[\mathrm{mrad}] \approx 3.3\, x_\mathrm{b0,h}~[\micro\meter]
\end{align}

Finally, Fig.~\ref{fig:rela-beam-twist}(d) shows the evolution of the normalized emittance in both the $x$ (solid curves) and $y$ (dashed curves) planes. Since the saturated tilt amplitude is small, the emittance growth in both directions is dominated by the phase-space filamentation and redistribution driven by the highly nonlinear force \cite{PhysRevLett.118.244801}. Consequently, the curves across both planes and all considered offsets—including the on-axis case ($x_\mathrm{b0,h}=0$)—follow a consistent pattern: a 
rapid initial rise followed by saturation.

\section{Discussion and conclusion\label{sec:dis}}
In RF accelerators, pulse-to-pulse transverse beam jitter is commonly characterized by the centroid position offset, $x_\mathrm{b,w}$, and the centroid angular offset, $x_\mathrm{b,w}^\prime$, where the subscript ``w'' indicates that the centroid quantities are evaluated over the bunch as a whole rather than for an individual slice. Along the accelerator lattice, their individual values vary continuously as betatron phase-space rotation periodically exchanges positional and angular misalignments; thus, neither quantity alone is conserved. In an uncoupled linear focusing lattice, however, the beam centroid follows the same single-particle transfer matrix as an individual electron. In the absence of acceleration or deceleration, the corresponding centroid Twiss invariant can be written as
\begin{equation}
    I_\mathrm{b} = \frac{x_\mathrm{b,w}^2 + (\alpha_x x_\mathrm{b,w} + \beta_x x_\mathrm{b,w}^\prime)^2}{\beta_x}.
\end{equation}
At locations where the Twiss parameter $\alpha_x \approx 0$, this invariant simplifies in terms of the rms beam size $\sigma_x = \sqrt{\beta_x \epsilon_{\mathrm{geo},x}}$ and angular divergence $\sigma_x^\prime = \sqrt{\epsilon_{\mathrm{geo},x}/\beta_x}$ to
\begin{equation}
    I_\mathrm{b} \approx \epsilon_{\mathrm{geo},x} \left[ \left(\frac{x_\mathrm{b,w}}{\sigma_x}\right)^2 + \left(\frac{x_\mathrm{b,w}^\prime}{\sigma_x^\prime}\right)^2 \right],
\end{equation}
where $\epsilon_{\mathrm{geo},x}$ is the geometric emittance.

In the plasma-density upramp commonly employed to match the incoming beam from the RF beamline into the plasma accelerator \cite{xu2016matching, PhysRevAccelBeams.23.011302}, the rapidly increasing focusing strength dramatically reduces the centroid position offset~\cite{PhysRevLett.118.174801, Lance2025PRL} while concomitantly amplifying the angular offset. This phase-space transformation represents a redistribution of the centroid jitter rather than a damping of the underlying invariant $I_\mathrm{b}$. Nevertheless, the maximum spatial displacement reachable over a betatron period—which governs the effective seed amplitude for the hosing instability—is given by
\begin{equation}
    x_\mathrm{b,w}^\mathrm{eff} = \sqrt{\beta_x I_\mathrm{b}}.
    \label{eq:effective_seed}
\end{equation}
Consequently, although $I_\mathrm{b}$ remains constant under ideal linear transport, the orders-of-magnitude reduction in $\beta_x$ along the upramp matching section directly leads to a proportional suppression of the effective physical hosing seed $x_\mathrm{b,w}^\mathrm{eff}$. Furthermore, the normalized effective offset, $x_\mathrm{b,w}^\mathrm{eff}/\sigma_x = \sqrt{I_\mathrm{b}/\epsilon_{\mathrm{geo},x}}$, is invariant under uncoupled linear optics, thereby providing a natural, dimensionless benchmark for specifying the initial misalignment of injected beams.

Applying linear single-particle transport independently to each longitudinal slice, the amplitude of any centroid misalignment $x_\mathrm{b}$ scales as $\sqrt{\beta_x}$. Consequently, the centroid tilt amplitude $\bar{\alpha} = \Delta x_\mathrm{b}/\Delta \xi$ scales with the local $\beta$-function according to
\begin{equation}
    \bar{\alpha} = \sqrt{\frac{\beta_x}{\beta_{x,\mathrm{RF}}}}\,\bar{\alpha}_\mathrm{RF},
    \label{eq:alpha}
\end{equation}
where the subscript ``RF'' denotes quantities evaluated at a reference position in the upstream injector. Here a linearly tilted beam is assumed for simplicity. Because the matched $\beta$-function in the plasma accelerator ($\beta_{x,\mathrm{PBA}} \sim \mathrm{mm}$) is several orders of magnitude smaller than that in conventional RF linacs ($\beta_{x,\mathrm{RF}} \sim 10$--$100~\mathrm{m}$), any pre-existing tilt is strongly de-amplified upon entrance into the plasma plateau. As a result, the initial tilt angle is expected to be small in realistic experimental injections, and the earlier demonstration cases with initial tilts of order $10~\mathrm{mrad}$ serve primarily to elucidate the underlying phase-mixing physics.

This optical scaling, however, has profound implications for downstream beam extraction. In beam-driven PBAs, provided the particle driver is free from hosing and induces sufficient ion motion, the witness bunch can be guided and realigned along the driver axis, effectively suppressing the saturated tilt ($\bar{\alpha}^\mathrm{s} = 0$)~\cite{Lance2025PRL}. In contrast, in laser-driven PBAs (or beam-driven setups where the witness bunch alone drives the ion motion), the background ions remain unperturbed prior to the witness bunch. The witness beam therefore develops a finite internal centroid tilt governed by the dynamic equilibrium between HI growth and witness-induced ion motion, as identified in this work. According to Eq.~\eqref{eq:alpha}, when the beam exits the plasma density plateau and enters the density downramp and subsequent magnetic transport beamline where the $\beta$-function expands back from the millimeter scale to $10$--$100\,\mathrm{m}$, this internally generated tilt is amplified by roughly one to two orders of magnitude ($\sqrt{\beta_{x,\mathrm{RF}}/\beta_{x,\mathrm{PBA}}} \sim 10$--$100$). Consequently, an apparently modest saturated tilt of $\sim 1\,\mathrm{mrad}$ at the plasma exit would be magnified to $10\sim 100\,\mathrm{mrad}$ during downstream transport. Such a large longitudinal-transverse correlation may induce severe projected emittance degradation and chromatic aberrations, highlighting the critical necessity of active tilt-mitigation strategies for high-energy colliders and advanced light sources based on PBAs.

In summary, we have systematically investigated the coupled dynamics of the HI and beam-induced ion motion in PBAs. Combining a simplified two-slice model with multi-slice PIC simulations, we demonstrated that the perturbed background ions suppress resonant hosing growth via both intra-slice phase mixing and inter-slice frequency detuning. Crucially, because this frequency detuning manifests only when the beam is tilted, mitigating hosing via ion motion inevitably drives the beam into a quasi-steady tilted state. The saturated tilt angle is governed by the dynamic interplay between hosing-driven centroid amplification and ion-motion-induced realignment, decoupling from the initial tilt and scaling predominantly with the initial head-slice offset. These findings elucidate the physical limits of hosing mitigation via ion motion and provide guidelines for beam matching and downstream transport in future plasma-based high-energy colliders and advanced light sources.

\begin{acknowledgments}
This work was supported by the Fundamental and Interdisciplinary Disciplines Breakthrough Plan of the Ministry of Education of China-JYB2025XDXM204, the National Grand Instrument Project No. SQ2019YFF01014400, National Natural Science Foundation of China No. 12375147, Beijing outstanding young scientist project, and the Fundamental Research Funds for the Central Universities, Peking University. The simulations were supported by the High-performance Computing Platform of Peking University.
\end{acknowledgments}

\section*{Data Availability}

The data that support the findings of this study are available from the corresponding author upon reasonable request.

\section*{Appendix A: PIC simulation setup}
The simulations were performed using the quasi-static, three-dimensional PIC code QuickPIC~\cite{QuickPIC2006,an2013improved} in a moving window propagating at the speed of light in vacuum, $c$. The numerical parameters for the six simulation cases are summarized in Table~\ref{tab:numerical}. Where present, the background plasma electrons and hydrogen ions were initialized with four macroparticles per cell. The time step for advancing the beam particles was set to $\Delta t = \lambda_\beta / (100 c)$, where $\lambda_\beta$ is the reference betatron wavelength. Systematic convergence tests with respect to the spatial grid resolution and time step were performed to ensure numerical fidelity. The initial witness beam parameters for both the nonrelativistic and relativistic ion-motion regimes are summarized in Table~\ref{tab:witness} for convenience.

\begin{table*}[t]
\caption{Numerical parameters for the six simulation cases.
NR and R denote the nonrelativistic and relativistic ion-motion
regimes, respectively. Box dimensions and grid numbers are given
in the order $(x,y,\xi)$ for QuickPIC and $(r,\xi)$ for QPAD. }
\label{tab:numerical}
\begin{ruledtabular}
\begin{tabular}{lccc}
Case
& Box dimensions ($k_\mathrm{p}^{-1}$)
& Grid cells
& Witness macroparticles \\
\hline
2-slice, NR
    & $0.95\times0.95\times1.4$
    & $256\times256\times128$ & $4.2\times10^6$ \\
2-slice, R
    & $0.95\times0.95\times2.24$
    & $1024\times1024\times512$ & $4.2\times10^6$ \\
Ion column, NR
    & $1.9\times1.9\times1.5$
    & $512\times512\times128$ & $4.2\times10^6$ \\
Ion column, R
    & $1.9\times1.9\times2.1$
    & $1024\times1024\times128$ & $4.2\times10^6$ \\
Wake, NR
    & $16\times16\times13$
    & $2048\times2048\times1024$ & $4.2\times10^6$ \\
Wake, R (QPAD)
    & $6\times13$ & $16384\times2048$ & $2.2\times10^{7}$ \\
\end{tabular}
\end{ruledtabular}
\end{table*}

\begin{table*}[t]
\caption{Initial witness beam parameters for the nonrelativistic
and relativistic ion-motion regimes.}
\label{tab:witness}
\begin{ruledtabular}
\begin{tabular}{lcccccc}
Case
& $\gamma_b$
& $\sigma_{x}=\sigma_{y}$ ($k_\mathrm{p}^{-1}$)
& $\sigma_{x^\prime}=\sigma_{y^\prime}$ (mrad)
& $L_b$ ($k_\mathrm{p}^{-1}$)
& $\varepsilon_{n,x}$ ($k_\mathrm{p}^{-1}$)& $\beta$ ($k_\mathrm{p}^{-1}$) \\
\hline
NR & 1000 & 0.056 & 1.3 & 1.19 & 0.07 & 44.7\\
R  & 49000 & 0.01 & 0.031 & 2 & 0.015 & 313\\
\end{tabular}
\end{ruledtabular}
\end{table*}

\section*{Appendix B: Beam realignment in an ion column}
\begin{figure}[!htbp]
\centering
\includegraphics[width=1.0\linewidth]{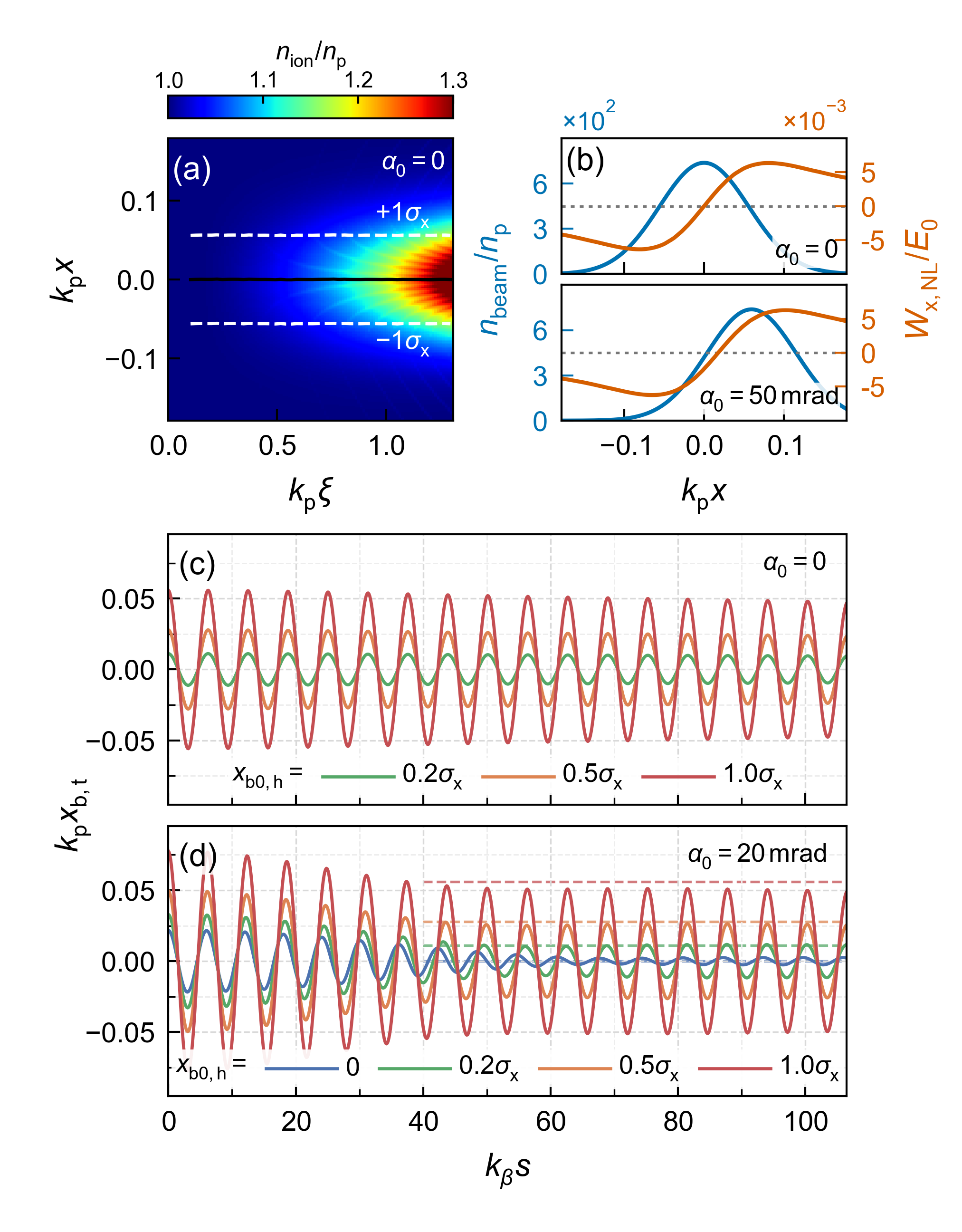}
\caption{\label{fig:ion_column} PIC simulations of witness beam transverse oscillations in an ion column in the nonrelativistic ion-motion regime. (a) Ion density distribution for an on-axis beam, where the dashed white lines indicate the $\pm1\sigma_x$ beam boundaries. (b) Transverse profiles of the beam density and nonlinear focusing force at the bunch tail for an aligned beam (top) and a tilted beam (bottom). (c), (d) Betatron oscillation of the tail-slice centroid for various initial offsets: (c) untilted beam; (d) beam with an initial tilt angle of $\alpha_0 = 20~\mathrm{mrad}$. The dashed lines in (d) indicate the corresponding oscillation amplitude of the bunch-head centroid.}
\end{figure}

Here, we consider only a witness beam propagating in an preformed ion column, adopting beam and plasma parameters identical to those in Sec.~\ref{sec:nonrela}. The background ion density distribution for an on-axis beam is shown in Fig.~\ref{fig:ion_column}(a), where the peak density reaches $1.3n_\mathrm{p}$ at the bunch tail. The relative positions of the nonlinear focusing force (red lines) and the beam density profile (blue lines) at the beam tail are presented in Fig.~\ref{fig:ion_column}(b). For an untilted beam, the center of the nonlinear force coincides with the tail-slice centroid. When the beam is tilted, the nonlinear force center lies between the axis and the tail-slice centroid. Aside from this transverse shift, the overall force profiles remain nearly identical in both cases.

The betatron oscillations of the tail-slice centroid under various initial conditions are shown in Figs.~\ref{fig:ion_column}(c) and \ref{fig:ion_column}(d). For an initially aligned beam, the center of the nonlinear force consistently coincides with the slice centroid; consequently, the centroid executes harmonic oscillations at the betatron frequency $k_\beta$ across all initial offsets considered. When the beam is tilted by $20~\mathrm{mrad}$, the oscillation amplitude of the tail slice gradually decays toward that of the head centroid as a result of intra-slice phase mixing. In addition, the nonlinear force induces an upward shift in the centroid betatron frequency of the tail slice. This frequency shift increases as the tilt angle $\alpha_0$ increases from $10$ to $50~\mathrm{mrad}$, but diminishes as the initial offset $x_\mathrm{b0,h}$ increases from $0.1\sigma_x$ to $\sigma_x$. Once the tail slice is realigned with the head, its oscillation frequency recovers to $k_\beta$.

\begin{figure}[!bp]
\centering
\includegraphics[width=1.0\linewidth]{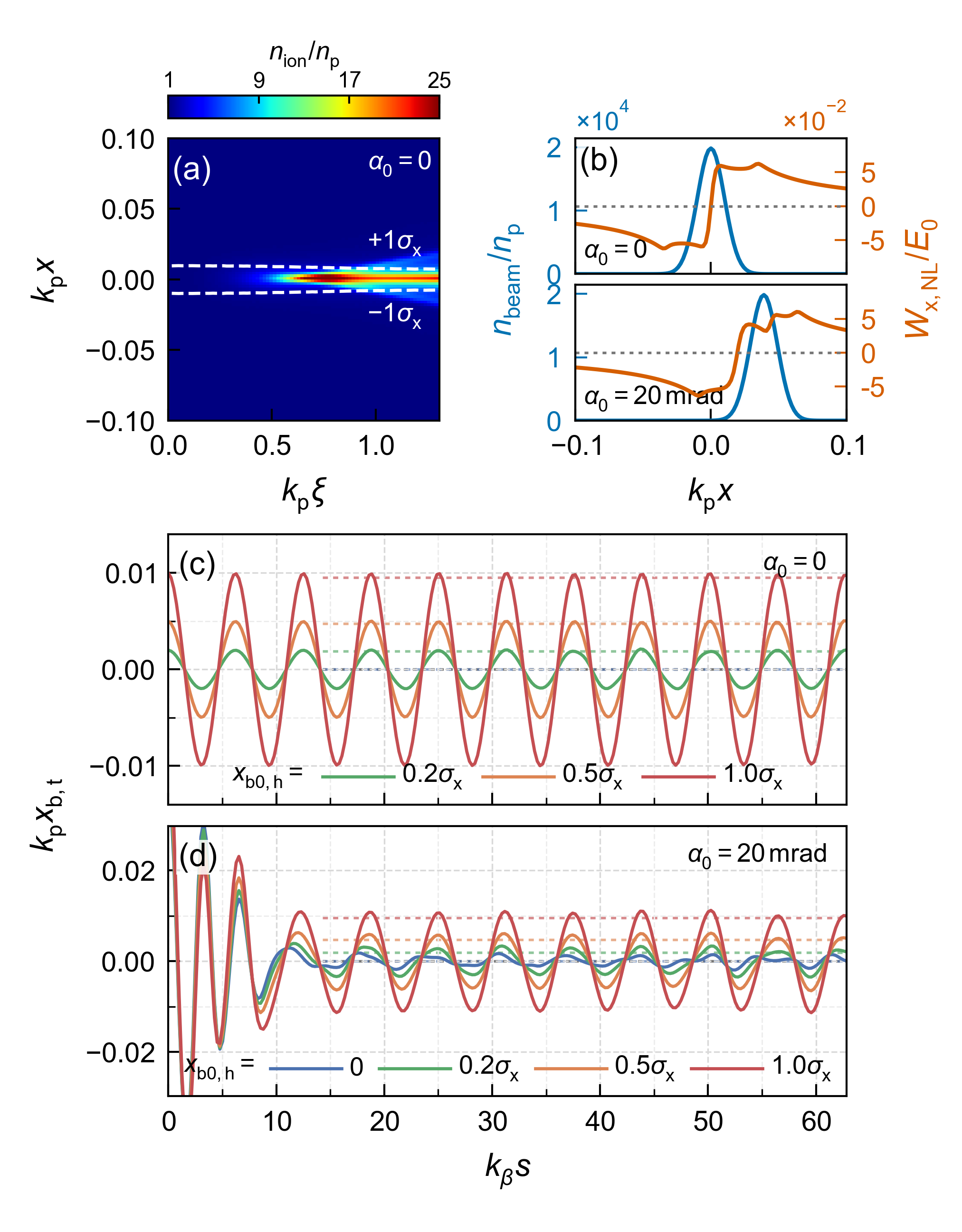}
\caption{\label{fig:relativistic} Same as Fig. \ref{fig:ion_column}, but for relativistic ion motion. }
\end{figure}

In the relativistic ion-motion regime, the ion density distribution for an on-axis witness beam is displayed in Fig.~\ref{fig:relativistic}(a). The ions are strongly collapsed toward the axis, forming a high-density, narrow column~\cite{PhysRevLett.118.244801}. The peak ion density rises rapidly along the beam, reaches a first maximum of $30n_\mathrm{p}$ at $\xi=0.65k_\mathrm{p}^{-1}$, and subsequently settles at approximately $25n_\mathrm{p}$ with mild axial oscillations. Figure~\ref{fig:relativistic}(b) compares the transverse profiles of the nonlinear focusing force and the beam density at the beam tail for an on-axis beam and a beam tilted by $\alpha_0=20~\mathrm{mrad}$. The transverse tilt distorts the force profile only mildly. Figures~\ref{fig:relativistic}(c) and \ref{fig:relativistic}(d) show the evolution of the tail-slice centroid for initially untilted and tilted beams, respectively. For the tilted beam, the highly localized and strongly nonlinear force associated with relativistic ion motion rapidly drives the tail centroid away from harmonic motion, resulting in substantial realignment toward the head centroid within just a few betatron periods.

\bibliographystyle{apsrev4-1}

\bibliography{refs_xinlu}
\end{document}